\documentclass[sigconf,nonacm]{acmart}
\AtBeginDocument{%
  }

\acmYear{2026}
\acmConference[ICAIF '26]{7th ACM International Conference on AI in
  Finance}{November 14--17, 2026}{Milan, Italy}

\usepackage{tabularx}

\usepackage{tikz}
\usetikzlibrary{arrows.meta, positioning, calc}

\definecolor{fiInk}{HTML}{123A4C}
\definecolor{fiL1}{HTML}{6FB2C6}
\definecolor{fiL2}{HTML}{2B8CA3}
\definecolor{fiL3}{HTML}{0E4457}

\newcommand{\reachmeter}[2]{%
  \begin{tikzpicture}[baseline=-0.4ex]
    \filldraw[fill=#1!18, draw=#1!45, line width=0.15pt, rounded corners=0.6pt]
      (0,0) rectangle (46pt,3.6pt);
    \fill[#1, rounded corners=0.6pt] (0,0) rectangle (#2*46pt,3.6pt);
  \end{tikzpicture}}
\newcommand{\tierdesc}[1]{%
  \begin{minipage}[t][32pt][t]{\linewidth}\centering #1\end{minipage}}
\newcommand{\tierrule}{\vspace{1.5pt}\hrule height 0.2pt width \linewidth
  \vspace{1.5pt}}

\begin{document}

\title{AI For Everyone: Measuring Assumptions and Mapping a Curriculum in
  Financial Services}


\author{Nidhi Singh}
\authornote{Corresponding author.}
\affiliation{%
  \institution{BNY}
  \city{Pittsburgh}
  \country{USA}}
\email{nidhi.singh@bny.com}

\author{Will Flanagan}
\affiliation{%
  \institution{Independent Researcher}
  \city{Pittsburgh}
  \country{USA}}
\email{wwflanag@alumni.cmu.edu}

\author{Sarah Epstein}
\affiliation{%
  \institution{BNY}
  \city{New York City}
  \country{USA}}
\email{sarah.epstein@bny.com}

\author{Ivan Wiryadi}
\affiliation{%
  \institution{Independent Researcher}
  \city{Pittsburgh}
  \country{USA}}
\email{iwiryadi@alumni.cmu.edu}

\author{Gisele DeWitt}
\affiliation{%
  \institution{BNY}
  \city{Pittsburgh}
  \country{USA}}
\email{gisele.dewitt@bny.com}

\author{Ananya Nagireddy}
\affiliation{%
  \institution{BNY}
  \city{Pittsburgh}
  \country{USA}}
\email{ananya.nagireddy@bny.com}

\author{Ana Alfaro Pizana}
\affiliation{%
  \institution{BNY}
  \city{Pittsburgh}
  \country{USA}}
\email{ana.alfaropizana@bny.com}

\author{James Usher}
\affiliation{%
  \institution{BNY}
  \city{Dublin}
  \country{Ireland}}
\email{james.usher@bny.com}

\author{Rajitha Ramanayake}
\affiliation{%
  \institution{BNY}
  \city{Dublin}
  \country{Ireland}}
\email{rajitha.ramanayake@bny.com}

\renewcommand{\shortauthors}{Singh et al.}

\begin{abstract}
  The democratized use of Large Language Models (LLMs) and Generative AI
  (GenAI) is transforming the way people live, work and learn. As a result,
  corporations are rapidly adopting LLMs to increase efficiency and empower
  employees. Although adoption of GenAI has been likened to that of the
  internet itself, the underlying themes of adoption are drastically
  different due to the innate usability of language models and limitations in
  an enterprise setting. This paper discusses how the democratized use and
  adoption of AI differ from other technologies, highlighting key patterns
  like usability and overestimation of capabilities. We connect these
  patterns to novel challenges and highlight key risks for poor adoption,
  such as improper use of AI caused by false assumptions about its ability.
  Lastly, we propose an organizational framework for training and upskilling
  users on AI in financial enterprise settings. We evaluate this framework
  through an actual case study, documenting its enterprise-scale adoption and
  measuring the prevalence of these assumptions among trained employees,
  while noting benefits, limitations and future improvements.
\end{abstract}

\ccsdesc[500]{Human-centered computing~Human computer interaction (HCI)}
\ccsdesc[300]{Applied computing~Enterprise computing}
\ccsdesc[300]{Applied computing~Education}

\keywords{AI adoption, AI literacy, Generative AI, Large Language Models, Upskilling, Enterprise AI, Financial Services, Responsible AI}

\maketitle

\section{Introduction}

Over the last few years, we've seen that GenAI, fronted by LLMs, transformed
from experimental technology in the IT sector to a core strategic asset that
reshapes all industries in the world.

GenAI adoption has rapidly changed in recent years, both on an individual
level and firm level. In the first seven months after release, people were
heavily using ChatGPT for various writing tasks such as code, articles, poems
and stories~\cite{chiarello2024future}, though now we see a much more diverse
set of use cases~\cite{handa2025economic, chatterji2025howpeople}. Even in a
work setting, the average daily number of ChatGPT messages rose from 213
million in June 2024 to 716 million in June
2025~\cite{chatterji2025howpeople}.

On the side of firm adoption, only 5.8\% of firms reported any AI use in 2017,
with manufacturing leading with the highest use at
12\%~\cite{mcelheran2024adoption}. Many companies were using AI technology
such as machine learning, often in conjunction with
robotics~\cite{mcelheran2024adoption}. Today, many companies are actively
pursuing LLMs and generative models as the next leap in efficiency gains.
This creates a real challenge in upskilling large numbers of employees
efficiently while building rational trust between people and systems, and a
corresponding need for strong playbooks that enable safe, effective,
democratized AI adoption.

In this paper, we explore a case study of what adoption can look like in a
financial enterprise setting. We ground this study against previous waves of
technological advancement. We also identify incorrect assumptions which could
act as a barrier to responsible deployment of AI, and highlight real instances
of these assumptions among employees of a large financial institution. These
three items are combined to provide a deliberate look at how AI is being
leveraged in financial enterprises.

\begin{figure*}[t]
  \centering
  \begin{tikzpicture}[
      font=\scriptsize,
      every node/.style={inner sep=0pt, outer sep=0pt},
      band/.style={draw=black!25, fill=black!3, rounded corners=2pt,
        text width=\dimexpr\textwidth-12pt\relax, align=center, inner sep=3pt},
      tier/.style={rounded corners=3pt, text width=104pt, align=center,
        inner sep=4pt, anchor=north},
      badge/.style={circle, text=white, font=\bfseries\tiny,
        inner sep=0pt, minimum size=9pt},
      flow/.style={-{Latex[length=4pt,width=3pt]}, draw=fiInk, semithick},
      fast/.style={-{Latex[length=3.5pt,width=2.5pt]}, draw=fiL2, densely dashed},
    ]
    \node[band, draw=fiL2, fill=fiL2!8] (top) at (0,0)
      {\textbf{\normalsize\color{fiInk}Firmwide AI Upskilling Program}\\[1pt]
       \textbf{\color{fiInk}Equitable Access + Responsible AI (Privacy \& Governance)}};

    \node[band, below=4pt of top] (entry)
      {\textbf{\color{fiInk}Entry \& Placement.} Employees are recommended to
       start at the appropriate level based on their role and skill profile.};

    \node[tier, draw=fiL1, fill=fiL1!9,
      below=15pt of entry.south west, anchor=north west, xshift=22pt] (l1)
      {\vphantom{Xg}\\[2pt]
       \tierdesc{Basic overview of AI \& LLM usage and capabilities, with a
         focus on effective basic prompting.}\tierrule
       \reachmeter{fiL1}{1.00}\\[0.5pt]
       {\color{fiInk}100\% target reach}};
    \node[tier, draw=fiL2, fill=fiL2!15, right=8pt of l1.north east,
      anchor=north west] (l2)
      {\vphantom{Xg}\\[2pt]
       \tierdesc{Builds on the basics with focus on applying AI to daily work
         through advanced prompting and workflow integration.}\tierrule
       \reachmeter{fiL2}{0.60}\\[0.5pt]
       {\color{fiInk}60\% target reach}};
    \node[tier, draw=fiL3, fill=fiL3!21, right=8pt of l2.north east,
      anchor=north west] (l3)
      {\vphantom{Xg}\\[2pt]
       \tierdesc{In-depth learning focused on designing and building solutions
         for real business challenges, culminating in hands-on agent building
         projects.}\tierrule
       \reachmeter{fiL3}{0.36}\\[0.5pt]
       {\color{fiInk}36\% target reach}};
    \node[tier, draw=fiL2!60, fill=black!3, right=8pt of l3.north east,
      anchor=north west, text width=88pt] (test)
      {\textbf{\color{fiInk}$\checkmark$ Test Out Option}\\[1pt]
       Fast-track for proven practitioners to appropriate level.};

    \node[badge, fill=fiL1] at ([yshift=-8pt]l1.north) {1};
    \node[badge, fill=fiL2] at ([yshift=-8pt]l2.north) {2};
    \node[badge, fill=fiL3] at ([yshift=-8pt]l3.north) {3};

    \foreach \n in {l1,l2,l3}
      \draw[flow] ([yshift=-2pt]entry.south -| \n) -- (\n.north);

    \draw[fast] (test.west) -- (l3.east |- test.west);

    \node[band, anchor=north] (deliv) at ($(entry.south |- l1.south)+(0,-7pt)$)
      {\textbf{\color{fiInk}Delivery Model --- Multiple Complementary Modes}\\[1pt]
       Live (instructor-led) \quad$\cdot$\quad Self-service (on-demand)
       \quad$\cdot$\quad Peer learning \& collaboration};

    \node[band, below=4pt of deliv] (assess)
      {\textbf{\color{fiInk}Assessment \& Verification}\\[0.5pt]
       Each level has defined certification criteria, such as learning
       assessments, activity completion, and attendance.};

    \node[band, below=4pt of assess] (prog)
      {\textbf{\color{fiInk}Progression: Know \& Understand $\rightarrow$ Use
       \& Apply $\rightarrow$ Evaluate \& Create $\rightarrow$ Lead \& Innovate}};
  \end{tikzpicture}
  \caption{Proposed AI Training Framework used by the FI in order to upskill
    employees while managing different learning styles and employee
    backgrounds.}
  \Description{A block diagram of a firmwide AI upskilling program. A top
    banner reads "Firmwide AI Upskilling Program: Equitable Access +
    Responsible AI (Privacy \& Governance)". Below it an "Entry \& Placement"
    band states that employees are recommended to start at the appropriate
    level based on their role and skill profile, with arrows leading down into
    three proficiency tiers shown side by side. The tiers are shaded in a
    single hue that darkens from Level 1 to Level 3, so the ordering is visible
    without relying on colour. Level 1 is a basic overview of AI and LLM usage
    and capabilities with a focus on effective basic prompting; its target
    reach is 100 percent. Level 2 builds on the basics with a focus on applying
    AI to daily work through advanced prompting and workflow integration; its
    target reach is 60 percent. Level 3 is in-depth learning focused on
    designing and building solutions for real business challenges, culminating
    in hands-on agent building projects; its target reach is 36 percent. Each
    tier shows its target reach as a
    horizontal meter, so the three together form a funnel narrowing from 100 to
    60 to 36 percent. A fourth box to the right offers a "Test Out Option", a
    fast-track for proven practitioners to the appropriate level; a single
    dashed arrow runs from it into Level 3, indicating that testing out is the
    route into the advanced tier. Below the tiers, a "Delivery Model" band
    lists three complementary modes: live instructor-led, self-service
    on-demand, and peer learning and collaboration. An "Assessment \&
    Verification" band states that each level has defined certification
    criteria, such as learning assessments, activity completion, and
    attendance. A final band shows the progression: Know \& Understand, then
    Use \& Apply, then Evaluate \& Create, then Lead \& Innovate.}
  \label{fig:framework}
\end{figure*}
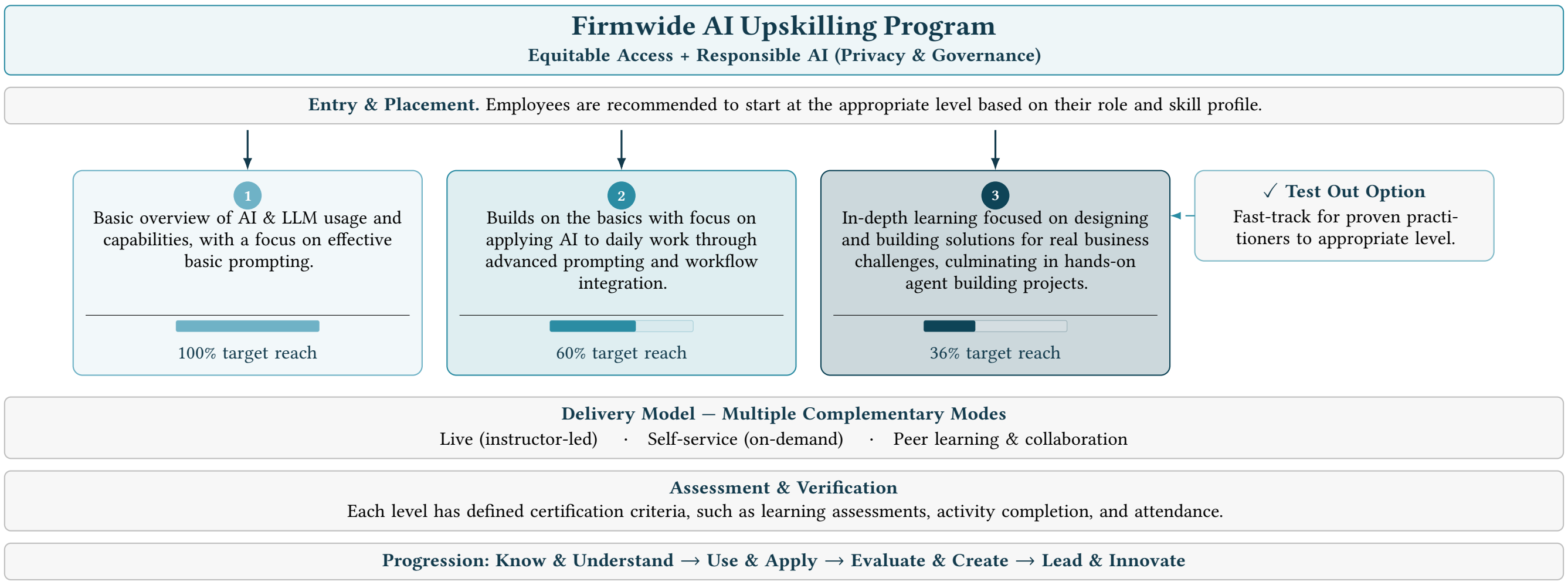

\section{Generative AI Adoption Landscape}

\subsection{Adoption Background}

The rapid adoption of GenAI is the result of converging technical, economic
and cultural forces that matured simultaneously in the early 2020s. Advances
in transformer architectures~\cite{vaswani2017attention}, large-scale
self-supervised learning~\cite{kaplan2020scaling} and abundant cloud-based GPU
compute created the foundation for general-purpose ``foundation models''
capable of a wide range of tasks without task-specific
training~\cite{bommasani2021foundation}, while API-based access and
open-source ecosystems lowered the barrier to experimentation, letting
organizations integrate state-of-the-art models without dedicated ML teams.

Unlike earlier AI cycles, GenAI diffused through a consumer-first pathway:
user-friendly chat interfaces, such as ChatGPT, made model capabilities
legible to non-technical audiences~\cite{chen2023howdo}. For the first time,
what became widely adopted and normal in personal life and across social
platforms also became a new normal in the
workplace~\cite{brynjolfsson2023genai, kapania2025synthetic}. This bottom-up
pressure accelerated enterprise investment cementing GenAI as a core
productivity, optimization and automation
technology~\cite{mckinsey2023economic}.

GenAI adoption has seen significant momentum across the enterprise landscape.
Research shows that from 2023 to 2025, the adoption of GenAI has risen from
33\% to 79\%, which is more than 2.4x improvement within two
years~\cite{mckinsey2025state}. Additionally, Anthropic found that 57\% of
interactions focused on augmenting human capabilities as opposed to automating
them~\cite{handa2025economic}.

However, when considering sector-specific adoption metrics, it is shown that
these adoption rates are heavily contributed by the IT and services sector.
When considering highly regulated industries such as financial services,
healthcare, pharma and medical products, and their main business services
(excluding supporting functions such as IT), the adoption rate is still
below 40\%~\cite{maslej2025aiindex}.

\subsection{Comparison to Previous Technological Waves}

Prior technological waves serve as a useful benchmark in understanding
society's reaction to the risk/reward tradeoff of new technology. Workplace
adoption of GenAI in the United States is currently around 27\% just two years
after the release of ChatGPT, which is similar to the 25\% adoption of PCs
three years after the release of the first mass market
computer~\cite{bick2024rapid}. Non-professional adoption shows a different
story with personal adoption of GenAI currently significantly higher than PCs
in the same time frame (e.g., 34\% vs 5\% for PCs)~\cite{bick2024rapid} and
overall adoption of GenAI reaching 39\% in the same amount of time that the
internet took to reach 20\%~\cite{bick2024rapid}. This could be due to the
friction of less available infrastructure for the internet and PCs. By the
time GenAI emerged, infrastructure (i.e., computers, cloud, internet, models
and APIs to access them) existed and immediately was accessible for the
majority of people. Hence, the primary constraint for institutional adoption
shifts to organizational readiness, including change management, skill
development and governance frameworks.

The WWW and social media are more similar waves, since both also launched onto
pre-existing infrastructure with immediate access. WWW adoption accelerated
quickly once browsers appeared in 1994--95, with 44\% of U.S. businesses
selling online and a further 36\% online in some form by end of
2000~\cite{usic2000state}. Social media adoption was similarly fast ---
Facebook and X reached 75 million and two million users within 2--4 years of
launch~\cite{archambault2012longitudinal}. In contrast, ChatGPT reached 700
million users in just three years~\cite{chatterji2025howpeople}.

Overall, despite differences in infrastructure and internet usage, it is
important to note that AI adoption is happening quickly and affecting many
people today. With the user base of ChatGPT alone reaching 10\% of the global
adult population~\cite{chatterji2025howpeople}, AI adoption signals a huge
cultural shift in human-computer interaction.

\subsection{Motivation for Adoption}

Expedited AI adoption can be attributed to three factors: high executive
interest, low infrastructure barriers from third-party cloud hosting, and
user-friendly design. These three factors are crucial for understanding AI use
while also laying out the framework for why adoption can be challenging.

In the most recent McKinsey Global study, a majority of respondents say that
they have felt an improvement of innovation with the use of AI, while almost
half reported improvement in customer satisfaction, employee satisfaction and
competitive differentiation~\cite{mckinsey2025state}. Additionally, it is
viewed that AI has a positive impact on productivity. It has been shown that AI
provides companies a mean time savings of 5.4\%~\cite{bick2024rapid}, a broader
10--45\% productivity gain across tasks~\cite{maslej2025aiindex}, and specific
gains such as a 14.2\% increase in customer-support issue resolution and a 26\%
increase in developer task completion~\cite{maslej2025aiindex}. This is
alongside employees reporting a cost benefit across fields like software
development, manufacturing and IT~\cite{mckinsey2025state}. Between the
various productivity gains and cost benefits, this has fueled executive
interest in adopting AI in enterprise settings.

Besides this, we can attribute such quick adoption of AI compared to other
technologies to its much lower costs and higher
user-friendliness~\cite{bick2024rapid}. A product like ChatGPT can be used on
existing hardware and can be used at a free or low cost. Users can now
interact with AI in a user-friendly, multi-turn conversation without the need
for data or modeling expertise~\cite{zamfirescu2023johnny}, and LLMs are now
capable of complex tasks past the initial use cases of translation and
summarization. With the same ease of providing a simple request, LLMs now can
automate tasks, improve efficiency, inform decision-making and
more~\cite{chkirbene2024llm}. All of this is conducive to adopting AI use for a
multitude of benefits in both personal and work life.

\subsection{Adoption Friction}

It should be noted that adoption and use do not necessarily equate to
literacy. This raises an issue of AI adoption; accessible use of AI does not
correlate with correct use. Many sources point toward AI literacy involving
three key practices: know and understand, use and apply and evaluate and
create~\cite{ng2021conceptualizing}. Most people are capable of the second
practice, but they often struggle with the other two. A 2025 global survey
found that while 66\% of respondents regularly use AI, about 50\% feel they do
not understand AI, with only 40\% having received any AI-related training or
education~\cite{gillespie2025trust}. So while AI usage and adoption may be
high, AI literacy appears to need further improvement.

For organizations, the most prominent barrier to adopting AI was lack of
resources and AI-proficient employees~\cite{ali2024hinders}. This is also seen
in a survey of U.S. adults where education and promotion of LLM benefits were
two ways to address concerns of non-users of
ChatGPT~\cite{draxler2023gender}. Additionally, while AI may seem
user-friendly, the average individual still often lacks the context to
properly use it. When tasked to prompt a chatbot in a study, many struggled to
understand what AI was capable of, over-generalized from isolated failures or
successes, or couldn't prompt effectively even with
guidance~\cite{zamfirescu2023johnny}.

Over-reliance on AI only worsens adoption friction due to potential negative
downstream effects. In one study on decision-making, users trusted AI advice
even when it contradicted available information, the user's own observations
or the advice of a human expert~\cite{klingbeil2024trust}. This is despite
54\% of people claiming they don't trust AI
systems~\cite{gillespie2025trust}. In another study, users consistently
overestimated how accurate LLMs were and struggled to determine correct from
incorrect answers~\cite{steyvers2025what}. This over-reliance on AI systems
can lead to misconceptions about the possible uses of GenAI, can negatively
impact future adoption of AI and diminish attention towards potential ethical
concerns.

\section{Common Assumptions}
\label{sec:assumptions}

The way individuals interact with LLMs is fundamentally different from how
they interact with other modeling and machine learning systems. Where
previously, specific expertise (e.g., computer science, statistics) was
required to create and utilize these models, the interaction between an
individual and an LLM is through natural language texts. Enterprise LLM
platforms, such as ChatGPT Enterprise or Claude Teams/Enterprise, provide any
individuals in financial institutions access to these models and require no
prior knowledge of models, systems or machine learning. They can type in
natural language queries, provide and upload data and receive an output they
expect.

The simplicity of this interaction pattern, akin to chatting with a colleague,
masks the complexity of the underlying systems and abstracts how LLMs work. On
one hand, this democratization of LLMs empowers individuals to automate
several operational tasks which are widespread in financial services, such as
information extraction, summarization, report drafting, validation, and
translation. On the other hand, this abstraction may lead to assumptions of
LLM capabilities, which in turn raise risks in financial enterprise settings,
as models do not signal to the user when additional knowledge is required.

As more people are given access to LLMs, risk moves away from central AI teams
to everyday users. Those users are now expected to decide how the tools are
used and how results are interpreted, even though they may not understand the
limits of the models. Provided with documented risks being realized from LLMs,
such as Air Canada's lawsuit~\cite{proctor2024aircanada}, legitimate questions
may be asked as to whether democratization is a correct approach. The next
sections walk through common incorrect assumptions which individuals make
within the FI.

\subsection{Assumption 1: LLMs Should Have Equivalent Accuracy in Processing
  Different Input Data Types}

While historically, machine learning and advanced modeling techniques were
leveraged by specific teams with significant expertise, some firms have chosen
to instead make them available to everyone. Foundational understanding of data
structures is a common requirement for Computer Science (CS) degrees, but this
knowledge is not common outside of CS. LLMs specifically process information
in linear sequences through next token prediction~\cite{vaswani2017attention}.
This can present a risk when different data structures are being utilized.
Spreadsheets are one example, with tabular data inputs being a documented
challenge within LLMs~\cite{ma2024spreadsheetbench, zhuSpreadsheetBench2}.

This issue is easy to understand, provided experience with data structures,
but becomes more complex when one lacks the requisite background knowledge.
This has a unique risk, as LLMs may be able to process spreadsheets with lower
dimensionality, giving the user false confidence only to fail as the sheets
become more complex~\cite{ma2024spreadsheetbench, zhuSpreadsheetBench2}. This
creates problematic experiences for users automating spreadsheet-related work,
especially when they don't recognize that the failure stems from the
underlying data structure rather than the task itself.

\subsection{Assumption 2: LLMs Can Solve Mathematical Equations Accurately and
  Consistently}

Another common assumption is that individuals believe LLMs can perform
accurate mathematical calculations in professional workflows. This challenge
often is caused when individuals are under the impression that LLMs function
like a calculator because they are doing math to make predictions. We also
have seen LLMs complete various mathematical benchmark tests with ranging
difficulties, from grade school arithmetic
(GSM8K)~\cite{cobbe2021training, llmstatsGSM8K} to competition mathematics
(MATH)~\cite{hendrycks2021measuring, llmstatsMATH}, with frontier models
having high scores.

However, LLMs remain unreliable in their ability to conduct mathematical
operations, as evidenced through fragile mathematical
reasoning~\cite{boye2025llm, mirzadeh2024gsmsymbolic}. It is shown that
perturbations in the prompt or question, irrelevant context, more complex
clauses or changes in the numerical value could degrade the model's
performance. LLMs are also found to exhibit errors and produce answers through
flawed logic. LLMs also remain inconsistent across repeated queries due to
their non-deterministic architecture. Their usability creates a paradox: users
infer capability and accuracy from high-level engagement alone, and
calibrating trust in LLM outputs remains an open problem. Bo et
al.~\cite{bo2024overconfidence} show that even UI-level interventions struggle
to mitigate overconfidence in GenAI outputs.

\subsection{Assumption 3: LLMs Are Capable of Ignoring Sensitive Data If Not
  Exposed to It Directly}

LLMs are capable of ingesting volumes of data and performing end-to-end
automated tasks from simple user prompting. However, as firms dole out
wide-scale AI adoption among employees at all
levels~\cite{mahmud2025exploring}, we see a potential risk of data privacy
violations, as LLMs are typically exposed to vast training datasets and their
pipelines can be retentive in nature~\cite{ayyamperumal2024current}. LLMs do
not have the innate ability to selectively ingest prompts in alignment with
internal governance frameworks. This places significant responsibility on the
individual user to vet inputs, and to enterprise teams to build custom
guardrails and preprocessing pipelines that meet the firm's data governance
standards. This especially impacts highly regulated firms like the FI, which
primarily deal with sensitive and highly classified information that can
impact results at production if not protected.

As interactions with LLMs become more prolonged and involve progressively
larger amounts of data, the risk of inadvertent data exposure grows. For
example, Claude Code usage statistics indicate that 35.8\% of code-related
interactions required additional human input to reach
completion~\cite{anthropic2025economicindex}. Rather than completing tasks in
a single, well-crafted prompt, users frequently provide successive
inputs---through prompts, copy-pasting, or file attachments---each of which
may introduce sensitive information.

Even if users apply crude masking, implement keyword blacklisting or provide
non-sensitive parts of a sensitive dataset to an LLM, it is still capable of
reconstructing patterns like the sensitive information from its exposure
during the training phase~\cite{feretzakis2024trustworthy}. Without a
firm-specific framework or real-time monitoring of user-fed
data~\cite{mahmud2025exploring}, an LLM does not safely process inputs with
sensitive data without potential impact on customers for a highly regulated
company.

\subsection{Assumption 4: RAG, Fine Tuning, Training and Prompting Mean The
  Same Thing}

Technical nomenclature around LLMs exhibits a degree of surface-level
accessibility that can mask incorrect assumptions, creating a barrier between
engineering and other divisions. These false assumptions can lead to incorrect
regulatory classification, faulty risk assessments or misaligned
responsibility between teams. Within the FI, board members of different
approval committees consistently noted that individuals from both technical
and non-technical backgrounds tended to misuse specific language around LLMs.
Mainly, the conflation of fine tuning, training, and Retrieval Augmented
Generation (RAG) was common due to the distinction between each being highly
technical.

Training is the fundamental act of constructing a model through learning on
specific data~\cite{goodfellow2016deep}. Within the context of LLMs,
foundation models are trained through an initial round of self-supervised
learning but can be fine-tuned to specific domains through additional rounds
of supervised learning. This round fundamentally alters the way networks
function~\cite{dai2015semisupervised}. RAG has no impact on the underlying
parameters of the model, as it is a form of non-parametric
memory~\cite{lewis2021rag} and acts as a method of in-context learning. This
is a critical distinction, as under regulations such as the EU AI Act,
alteration of model weights and parameters changes whether an organization is
categorized as a developer or deployer of an AI system. Understanding this
distinction broadly across the organization is critical to regulatory
compliance and accurate risk management.

\subsection{Assumption 5: Evaluation On Synthetic Data Is an Equivalent Proxy
  for Production Data}

Advances in GenAI have led to an expansion of the use of synthetic
data~\cite{kapania2025synthetic}. Synthetic data is most appropriate in
contexts where the underlying structure of the information is critical, but
the actual content is sensitive or confidential. Check processing illustrates
this well: an AI agent extracting patterns like fixed-length alphanumeric
identifiers needs to learn the format, not the private values themselves, so
synthetic data replicating that structure enables early development and
testing while protecting sensitive information. In contrast, synthetic data is
not suitable for modeling tasks that require accurate representation of
real-world behaviors or interactions, such as credit risk prediction or market
response analysis, where deviations from actual distributions could lead to
misleading conclusions.

Nonetheless, at financial institutions, internal AI model development has
revealed that overreliance on synthetic data can further the distance between
model outputs and material reality. Early-stage AI agents are appropriately
tested during development, but often in highly simulated environments, so the
metrics and behavioral outcomes reported to oversight bodies may not reflect
real-world financial conditions. As with traditional machine learning, it is
beneficial to ensure a hold out dataset of high quality data is leveraged to
do validation such as conducting a beta test of production use.

\section{Upskilling Approach Case Study}

In an effort to address these common assumptions and boost AI proficiency, the
FI has adopted an in-depth upskilling training program across the firm,
combining internal expert-led sessions, partnerships with external education
platforms, AI usage conferences, and bootcamps. Each employee must complete a
responsible AI training before being granted tool access, ensuring compliance
with data privacy and governance measures. Upskilling lets employees advance
their skills alongside new industry developments, and doing so well can save
the firm time and resources~\cite{ejbmr2024upskilling}.

To operationalize this strategy, the FI structured AI learning around a
three-tier proficiency model: Level 1 (L1) establishes foundational
understanding, safe-use practices and awareness of AI capabilities and
limitations; Level 2 (L2) translates that foundation into practical
application and workflow integration; and Level 3 (L3) advances specialized
practitioners through deeper applied capability and rigorous assessment. The
program targets 100\% enterprise-wide reach at L1, 60\% at L2 and 36\% at the
advanced L3.

For non-technical employees, this exposure breaks down negative assumptions
about AI usage (i.e., treating AI as an end rather than a means) and
introduces core AI features, basic prompt engineering, and practical use cases
like summarization, drafting and information retrieval. Technically inclined
employees instead receive more advanced tools and techniques, such as Python
coding tools and evaluation metrics.

\subsection{Proposed Framework}

The upskilling approach is anchored by a hands-on program embedding
instruction within business-aligned projects. Our analysis focuses on L3, the
critical transition point where participants move beyond foundational
awareness to apply AI concepts to real business challenges. They achieve this
through expert-led live sessions, learn-by-doing assignments, mentor-supported
project delivery, assessments and final deliverables.

To support enterprise-scale adoption while preserving consistent standards,
the program combined in-person bootcamps with scaled self-service pathways,
certification tracks and assessments. By early April 2026, self-service access
had scaled through on-demand portals, with more than 8,000 employees invited
and over 1,000 starting the pathway in the first week. Self-service pathways
mirror the in-person curriculum, resulting in the same L3 certification,
broadening participation without diluting the credibility of the learning
outcomes~\cite{zhang2025knowledge}. Employees select paths aligned with their
role and technical expectations, with more technically inclined employees
typically entering more advanced cohorts.

Each tier's content is aligned with the knowledge employees are most likely to
hold at that stage, ensuring every employee builds the foundational knowledge
needed to use AI effectively regardless of background. L1 best addresses
Assumptions 1 and 2, since both concern capability limits every user should
understand before relying on AI for daily tasks. L2 best addresses Assumption
3, since the risk of handling sensitive data only becomes concrete once
employees integrate AI into actual business processes, especially in financial
services. L3 best addresses Assumptions 4 and 5, which concern AI
methodologies and productionized use which are considerations that matter most
for employees building and deploying solutions at scale.

\subsection{Survey Results}

Having established these five assumptions and how the curriculum tiers address
them, we now measure how prevalent they are among employees. In July 2026, we
surveyed employees participating in the L3 bootcamp for the first time. The
optional survey was administered during the first week of the bootcamp, before
participants had been substantially introduced to AI topics, to capture
baseline understanding. Since no post-training remeasurement was conducted,
this survey should be read as a snapshot of assumption prevalence prior to
training, not as evidence of the curriculum's effect.

The survey consisted of seven statements, which respondents identified as
``True,'' ``False,'' or ``I don't know.'' We received 166 fully anonymized
responses, with no identifying employee information captured. L3 bootcamp
cohorts are curated to include a diverse group of employees across business
lines, experience levels, and locations.

The average score was 79.3\%, equivalent to about 5.5 of 7 statements correct.
Only 32.5\% of respondents answered all seven correctly, while 23.5\% answered
near perfect (1 wrong), and 44\% got two or more statements wrong.
Table~\ref{tab:survey} shows how accuracy varied considerably across
individual assumptions, though very few respondents got most or all statements
wrong. Notably, the two statements testing mathematical non-determinism
(Assumption 2) scored highest and most consistently (94.0\% and 92.2\%
correct), suggesting this assumption is close to common knowledge even before
complex formal training. By contrast, the synthetic-data (Assumption 5) and
tabular-data (Assumption 1) statements remained the weakest even within this
advanced cohort, indicating these two assumptions carry the highest residual
risk and may warrant heavier emphasis earlier in the curriculum before
employees reach L3. The two statements testing Assumption 4 also diverged more
than any other pair (77.1\% vs.\ 82.5\%), suggesting the
training-versus-fine-tuning distinction and the RAG-versus-fine-tuning
distinction may not be understood with equal clarity, even though both fall
under the same base assumption.

Overall performance on the survey was high, likely explained by respondents
being drawn from the L3 pathway, the most advanced tier. These employees might
have already completed L1 and L2 or brought substantial prior AI experience,
reducing their exposure to some of the more foundational assumptions. This
also means the sample does not reach the L1 population, where Assumptions 1
and 2 are argued to be most concentrated. Even so, this data remains valuable:
it shows that employees, even at an advanced proficiency level, continue to
struggle with specific assumptions, and that very few respondents answered
every statement correctly.

\begin{table*}[t]
  \caption{Baseline accuracy on seven true/false statements testing common AI
    assumptions, administered to L3 bootcamp participants in July 2026
    ($N=166$) prior to substantial AI training exposure. Each statement maps to
    one of the five assumptions in Section~\ref{sec:assumptions}.}
  \label{tab:survey}
  \begin{tabularx}{\textwidth}{cXcrrr}
    \toprule
    Assumption \# & Statement Tested & Correct Answer & \% Correct & \% Incorrect & \% Unsure \\
    \midrule
    1 & An LLM is able to reason equally on tabular data (Excel) as it can on textual data (sentences in a Word document). & False & 71.1\% & 27.7\% & 1.2\% \\
    2 & An LLM will always generate the same output when asked to do complex mathematics. & False & 94.0\% & 4.8\% & 1.2\% \\
    2 & It is possible for an LLM to get a math problem right once, but fail to answer correctly if asked a second time. & True & 92.2\% & 7.2\% & 0.6\% \\
    3 & An LLM by itself is capable of censoring/removing sensitive data from a prompt before it is processed. & False & 82.5\% & 13.3\% & 4.2\% \\
    4 & Training a foundation model is the exact same process as fine-tuning it. & False & 77.1\% & 18.1\% & 4.8\% \\
    4 & Retrieval augmented generation and fine-tuning are the same thing. & False & 82.5\% & 8.4\% & 9.0\% \\
    5 & Synthetic data is mostly unable to be used as a complete stand-in for production data. & True & 56.0\% & 41.0\% & 3.0\% \\
    \midrule
    --- & Overall (mean across all statements) & --- & 79.3\% & --- & --- \\
    \bottomrule
  \end{tabularx}
\end{table*}

\subsection{Adoption Metrics in the FI}

Evidence of the framework's reach can first be seen in participation and
certification volumes across the institution. Between the introduction of the
bootcamp in August 2025 and April 2026, more than 41,000 completions have been
seen in the AI-related learning pathways, including more than 26,000
completions from L1, more than 12,000 from L2, and more than 2,000 from L3. It
should be noted that we measure completion and not employees since employees
could choose to complete multiple learning pathways. In addition, over 2,000
employees earned the L3 certification through the bootcamp pathway, a program
which maintained a graduation rate of 85\% as of April 2026. Taken together,
these figures suggest that the institution was able to operationalize AI
learning at a scale consistent with enterprise-wide adoption goals.

In a global study of AI usage in the workplace, it was seen that only about
31\% of workers use AI on a daily or weekly basis and 42\% rarely or never use
it~\cite{gillespie2025trust}. Additionally, 70\% of workers rely on free and
publicly available AI tools while only 40\% of workers receive some AI tools
from their employer~\cite{gillespie2025trust}. In contrast, the FI's programs
are associated with widespread adoption and depth of use, with clear
year-to-date gains in utilization and depth. 2026 accomplishments include 99\%
adoption (47,000 employees), 69\% weekly active users (32,000+), and
${\sim}$54\% daily power users (25,000+ across AI tools). In terms of
utilization increase, weekly active users (users who use AI once a week) grew
from 26,000 to over 32,000 (a 23.1\% increase). In terms of depth, daily power
users (users who use AI once a day) rose from ${\sim}$18,000 to over 25,000 (a
38.9\% increase). Continuous reskilling is associated with greater employee
confidence in and trust toward AI systems~\cite{oladele2025case,
  daly2025shifting}, consistent with the FI's own bootcamp surveys, where 80\%
of respondents reported feeling confident in their ability to apply new AI
knowledge to their work going forward.

\begin{figure*}[t]
  \centering
  \includegraphics[width=0.70\textwidth]{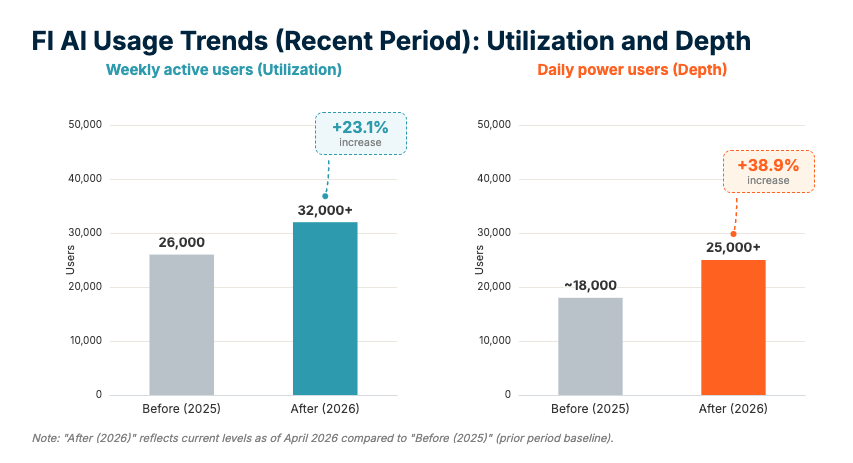}
  \caption{FI's adoption metrics from 2025 baseline to April 2026 across 2 key
    domains: weekly active users (using AI at least once a week) and daily
    power users (using AI at least once a day).}
  \Description{Two bar charts side by side, titled "FI AI Usage Trends (Recent
    Period): Utilization and Depth". The left chart, "Weekly active users
    (Utilization)", shows 26,000 users before (2025) rising to over 32,000
    after (2026), annotated as a 23.1 percent increase. The right chart,
    "Daily power users (Depth)", shows approximately 18,000 users before
    (2025) rising to over 25,000 after (2026), annotated as a 38.9 percent
    increase. Both charts use a vertical axis of users from 0 to 50,000. A
    footnote states that "After (2026)" reflects current levels as of April
    2026 compared to "Before (2025)", the prior period baseline.}
  \label{fig:adoption}
\end{figure*}

\subsection{Limitations}

One limitation of the case study is that, while the curriculum's tiers align
with these common assumptions about AI, we cannot establish whether this
training framework actually reduces these assumptions. The survey was
administered only at the start of a recent L3 bootcamp, and no post-training
results were gathered. Respondents may also not be representative of the
broader FI or of other industries, since participation was optional and only a
fraction of the eligible population took part, potentially skewing responses
toward more engaged or confident employees. The survey was administered
exclusively to L3 participants and does not capture L1 or L2 populations,
likely understating overall assumption prevalence across the enterprise. Even
so, the survey shows that these assumptions persist even among a
self-selected, more experienced group of employees, highlighting the need for
a curriculum that addresses these or similar assumptions given their potential
negative impact on AI adoption and business processes at enterprise scale.

Another limitation is that the case study is correlational and does not
establish causality. Observed increases in training participation, AI usage,
and downstream execution outcomes are consistent with the upskilling framework
being effective, but the analysis does not isolate it from other contributing
factors such as executive sponsorship, broader institutional investment in AI,
improved tool accessibility, growing familiarity over time, peer effects, and
external market momentum around GenAI. The findings should therefore be
interpreted as evidence of association rather than as definitive proof that
the upskilling model alone caused the observed outcomes.

Finally, a standardized, cohort-based bootcamp model may not fully account for
heterogeneity in learner background, pace, and technical readiness. Although
tiered proficiency pathways provide structure and scalability, they cannot
completely eliminate variation among participants in prior experience,
learning speed and comfort with technical material. This creates an inherent
tradeoff between enterprise-scale delivery and individualized support.
Consequently, some participants may require more tailored guidance,
alternative instructional formats, or additional time to reach the intended
level of proficiency. This limits the extent to which the framework can be
equally effective across all employee populations, particularly those with
less technical experience or less capacity for intensive cohort-based learning.

\section{Conclusion}

In this work, we present an example of AI adoption within an enterprise
environment, benchmarked against other major technological revolutions, such
as the introduction of computers, the World Wide Web and modern social media.
However, AI stands out for its unprecedented adoption due to factors such as
existing infrastructure, low costs, and high economic benefits. We also
highlight important frictions preventing AI adoption, including gaps in
training and trust, and the need for human oversight. Overall, the drivers and
friction behind AI adoption are necessary foundations to understanding common
assumptions surrounding AI and how to best train employees.

We further delve into the topic of AI assumptions as a necessary warning to
the dangers of fast adoption without proper training and understanding. The
assumptions include that LLMs handle all data types equally well, they perform
mathematical equations reliably, they can avoid using sensitive data, all
methods of improving their performance are interchangeable, and synthetic data
is an adequate substitute for production data. We ground these assumptions in
a real enterprise survey showing how employees of diverse backgrounds display
them in everyday work, underscoring how independent AI exploration can lead to
downstream issues in highly regulated industries like financial services when
employees overestimate an LLM's abilities.

Finally, we analyze a proposed upskilling structure through a real case study
within the FI, a multi-tiered education system tailoring topics to the learner's
skill level, with its highest tier built around a hands-on bootcamp of
subject-matter-expert (SME)-led lectures and technical assignments. This structure
directly mitigates the common assumptions about AI while addressing adoption
frictions: within the FI, it is correlated with a large uptick in completed
trainings, regular users and confidence in using AI, alongside increases in AI
usage and employee-led AI solutions addressing friction points
enterprise-wide.

We offer this case study as a unique example of one way AI has been supported
within a large, multi-national financial institution. We scope our framing to
financial enterprise settings because that is where our evidence was gathered,
but expect much of the approach to transfer: the assumptions we document
reflect how people reason about language models rather than anything specific
to finance, and the tiered structure depends on organizational scale rather
than on industry. Aspects of the methodology can therefore transfer across
industries and enterprises without adopting the entire structure, though the
structures which allow for this level of support may not be directly
generalizable.
Adoption of AI is not just a technical challenge, but rather a socio-technical
one. This case study shows how one organization went about solving it.

\section{Future Work}

Several avenues can extend this research. We studied only one way of
conducting upskilling bootcamps, so identifying alternate ways to scale the
experience for both hosts and participants remains important. A more
sustainable engagement model for SME participation is especially needed, since
participant feedback noted the difficulty of balancing in-demand SMEs against
dedicated teachers less involved in building and using the newest technologies.
We also studied only a standardized structure of set lectures and assignments;
adaptive courses, fewer lectures, varied assignment types, and more diverse
project groups are all worth pursuing. The content itself warrants study too:
the FI's bootcamp deliberately omits advanced topics such as creating LLMs,
deep learning and fine-tuning, as they are not applicable to its employees, but
it remains open whether such material would burden learners with perceived
limited value and complexity or instead give them a deeper understanding of how
AI systems work, further limiting common assumptions and easing collaboration
with AI experts.

A crucial next step is re-administering the assumptions survey after training
and across all proficiency tiers, alongside a more experimental test of the
effects of bootcamp upskilling on AI outcomes across industries. Our research
focuses on a specific case study in the FI and establishes correlational
relationships only; while aspects of the bootcamp may correlate with better AI
understanding and higher AI impact, the true nature of the relationship cannot
be revealed without an experimental study. Future research should also examine
the variables that moderate training and adoption --- retraining, employee age
and experience, business domain, AI perspectives and trust, and long-term
effectiveness --- and test how far a bootcamp structure translates to other
industries and to employees of differing backgrounds.

\section*{Conflict of Interest Declaration}

The authors of this work are current or former employees of BNY, the entity
identified as ``FI''. We make a good faith attempt to analyze and engage with
the subject matter, data, and limitations within this paper.

\begin{acks}
The authors used AI-assisted tools during the preparation of this work,
specifically for image generation, exploratory data analysis, and editorial
proofreading. All AI-generated content was manually reviewed by domain experts
before use.
\end{acks}

\bibliographystyle{ACM-Reference-Format}
\bibliography{references}

\end{document}